\RequirePackage[T1]{fontenc}
\documentclass[fleqn]{2023SCGE}
\usepackage{microtype}
\usepackage{amsmath}

\usepackage{aas_macros}

\usepackage{amssymb,amsmath}
\usepackage{xspace}
\usepackage{multirow,array}
\usepackage[percent]{overpic}

\usepackage{enumitem}
\usepackage{xcolor}

\graphicspath{{./}{Figures/}}

\usepackage{xcolor}

\newcommand{\ud}{\mathrm{d}}
\newcommand{\msunh}{h^{-1}\mathrm{M}_\odot }
\newcommand{\mpch}{h^{-1}\mathrm{Mpc} }
\newcommand{\kmpch}{h\mathrm{Mpc}^{-1} }
\newcommand{\Rid}{R_{\rm id}}
\newcommand{\Rvir}{R_{\rm vir}}
\newcommand{\Mvir}{M_{\rm vir}}

\newcommand{\Mein}{M_{\rm ein}}
\newcommand{\nuein}{\nu_{\rm ein}}

\begin{document}
\ensubject{subject}

\ArticleType{Article}
\SpecialTopic{SPECIAL TOPIC: }
\Year{2026}
\Month{April}
\Vol{66}
\No{1}
\DOI{??}
\ArtNo{000000}
\ReceiveDate{--}
\AcceptDate{--}

\title{HEDRA I: Universal descriptions for ingredients of the Halo modEl based on the Depletion RAdius}{HEDRA I: Universal descriptions for ingredients of the Halo modEl based on the Depletion RAdius}

\author[1,2,3]{Yifeng Zhou}{}
\author[1,2,3]{Jiaxin Han}{{jiaxin.han@sjtu.edu.cn}}
\author[1,2,3]{Zhao Chen}{}
\author[4,5]{Liang Gao}{}
\author[1,2,3]{Swati Gavas}{}
\author[1,2,3,4]{\\Yipeng Jing}{}
\author[1,2,3]{Wenting Wang}{}
\author[1,2,3,4]{Xiaohu Yang}{}
\author[1,2,3]{Yu Yu}{}
\address[1]{Department of Astronomy, School of Physics and Astronomy, Shanghai Jiao Tong University, Shanghai 200240, China}
\address[2]{State Key Laboratory of Dark Matter Physics, School of Physics and Astronomy, Shanghai Jiao Tong University, Shanghai 200240, China}
\address[3]{Key Laboratory for Particle Astrophysics and Cosmology (MOE)/Shanghai Key Laboratory for Particle Physics and Cosmology, Shanghai 200240, China}
\address[4]{Tsung-Dao Lee Institute, Shanghai Jiao Tong University, Shanghai 200240, China}
\address[4]{School of Physics and Astronomy, Beijing Normal University, Beijing 100875, People’s Republic of China}
\address[5]{School of Physics and Microelectronics, Zhengzhou University, Zhengzhou 450001, China}

\AuthorMark{Zhou Y.}

\AuthorCitation{Zhou Y., et al.}

\abstract{
Recent works have demonstrated that extending the halo boundary to a dynamically motivated radius, such as the depletion radius, could result in a more concise and physical halo model of the large-scale structure, overcoming the halo exclusion issue inherent to the classical model. To extend this \textbf{H}alo mod\textbf{E}l based on the \textbf{D}epletion \textbf{RA}dius (\textbf{HEDRA}) to different redshifts and cosmologies, we investigate the halo demographics required by the model, including the halo mass function, halo bias, and the reduced halo--halo correlation function under the new halo boundary definition. Our analysis self-consistently accounts for two coupled effects caused by the boundary redefinition: halo exclusion that reshapes the host--subhalo relation and the reassignment of mass associated with the extended halo profiles. Using numerical simulations spanning 129 $w_0w_a{\rm CDM}+\Sigma m_{\nu}$ cosmologies, we find that the halo mass function and halo bias of the new halo catalog are nearly universal, with RMS fractional scatter across cosmologies and redshifts of $\sim7\%$ and $\sim3\%$, respectively. The reduced halo--halo correlation function also exhibits approximate universality in the quasi-linear regime, with residual deviations at the $\sim10\%$ level. We provide fitting functions that describe the universal trends of these halo demographics with comparable accuracy. These approximately universal descriptions facilitate the application of HEDRA across cosmologies and its extension to different tracers and statistics. Our results also provide new insight into the non-universality of halo properties associated with the choice of halo boundary.
}



\maketitle

\begin{multicols}{2}

\section{Introduction}
In the late-time Universe, the matter density field is dominated by highly nonlinear collapsed structures known as dark matter halos. %Inspired by this intuition, 
This picture has motivated the development of the halo model (see, e.g., \cite{cooray2002halomodel,Asgari23halomodel}, for reviews), a flexible framework that has been refined over the past few decades. Within this framework, the matter distribution is described in terms of the halo distribution and halo properties. Several well-established theories for halo formation and evolution are incorporated into this framework to specify the model ingredients: the spherical collapse model \cite{gunn1972SCmodel} sets the critical threshold for halo formation; the extended Press--Schechter (EPS, \cite{PS1974,EPS1991,Lacey1994Merger}) formalism predicts the halo mass function and merger rates; and the peak--background split (PBS, \cite{Mo1996PBS,Sheth2001PBS}) theory connects halo abundances to their large-scale clustering. The performance of the halo model in various cosmologies therefore depends on accurate modeling of these ingredients.

Motivated by spherical collapse, halo masses are commonly defined using a spherical overdensity (SO) criterion, with different choices of overdensity threshold and reference density. The resulting differences in halo properties complicate the choice of ingredients for halo-model calculations. However, the tests of A.~J. Mead et al.~\cite{Mead2021HMCODE} show that the simplistic halo model constructed with SO-based ingredients exhibits a general and significant underprediction of power in the transition region between the two-halo and one-halo terms. This defect is inherent to the model itself, and no existing choice of ingredients leads to a significant improvement in this regime.

The transition scale lies outside the conventional halo radius, where halos are surrounded by non-virialized layers beyond the equilibrium region (see \cite{Han26}, for a review). Studies in real space strongly suggest that the mismatch between the SO radius and the physical halo edge is responsible for this problem. For instance, E. Hayashi and S.~D.~M. White~\cite{Hayashi2008understanding} found that extending the one-halo profile to the scale where it equals the two-halo term alleviates this deficiency. B. Diemer and A.~V. Kravtsov~\cite{Diemer2014dependence} showed that suppressing the halo profile at the splashback radius yields a better description of the matter density profile around halo centers. R. Garc{\'\i}a et al.~\cite{Garcia2021redefinition} further demonstrated that the one- to two-halo transition coincides with the minimum of the ratio of the halo-matter to the matter-matter correlation functions. From a dynamical perspective, M. Fong and J. Han~\cite{Fong2021depletionradius} attributed this transition to the depletion of matter as halos accrete material from their surroundings, which produces a trough in the normalized density profile. They proposed characterizing the transition by the location of the extremum of the mass flow rate, namely the depletion radius $\Rid$, and thereby defining a more physical halo boundary. The associated density and velocity features have also enabled observational measurements of the depletion radius~\cite{Fong2022depletion,Li2021depletion}. Finally, Y. Zhou and J. Han~\cite{Zhou&Han25} adopted the statistical properties of halos defined by the depletion radius as halo-model ingredients, and successfully resolved the transition issue without introducing ad hoc fixes. Encouraged by this success, we extend the depletion-radius-based halo model across a broader cosmological parameter space to enable accurate cosmological constraints.

To apply the halo model to cosmological constraints, its ingredients must be characterized across cosmologies and redshifts. Within the excursion-set framework, the mass function is expected to be universal when expressed in terms of the peak height $\nu$. In practice, the HMF measured with conventional SO definitions exhibits departures from this universality. Measurements from numerical simulations have revealed statistically significant departures from universality across redshifts and cosmological models \cite{Tinker2008nouHMF,Courtin2011nouHMF,Bhattacharya2011nouHMF,McClintock2019emuHMF,Nishimichi2019emuHMF,Bocquet2020emuHMF,Chen2025Semulator2}. These departures correlate strongly with the adopted halo-mass definition \cite{Despali2016uHMF,Diemer2020Anonuniversality,Li2025uHMF}, indicating that halo identification itself is an appreciable source of the apparent non-universality. For a given mass definition, several studies have introduced explicit cosmology- and redshift-dependent corrections to improve the accuracy of halo abundance predictions \cite{Watson2013uHMF,Ondaro-Mallea2022nouHMF,Castro2023nouHMF,Gavas2023nouHMF,Fiorilli2025nouHMF}. Nevertheless, a physical understanding of these cosmological dependencies remains limited, posing an open challenge in modeling the HMF across cosmologies.

An alternative route toward accurate HMF modeling is to reconsider the halo mass definition itself. For example, the splashback~\cite{Diemer2020Anonuniversality} %\jx{wrong citation} 
and FoF~\cite{Li2025uHMF} HMFs have been found to be more universal. In addition, using deep learning techniques, N. Guo et al.~\cite{Guo2024universality} demonstrated that the apparent non-universality associated with the SO mass definition is strongly correlated with the recent mass accretion history~\cite{Courtin2011nouHMF,Ondaro-Mallea2022nouHMF}. 
These results suggest that halo definitions incorporating outer regions shaped by recent accretion could yield a more universal HMF, thereby motivating physically grounded alternatives to conventional SO masses. For the depletion radius, subsequent studies \cite{Gao2023depletionradius, Zhou2026accretion} have shown that the ratio of the depletion radius $\Rid$ to the virial radius $\Rvir$
%\jx{introduce the symbols first} 
is largely insensitive to halo mass, but depends strongly on the mass accretion rate. This connection motivates testing whether a depletion-based halo definition can absorb some of the accretion-history dependence responsible for HMF non-universality.

Beyond the HMF, other properties of depletion-radius %\jx{Rid halo is kind of informal. better call depletion halo} 
halos also exhibit universal behavior. Y. Zhou and J. Han~\cite{Zhou&Han23} found that the reduced halo--halo correlation function of $\Rid$ halos displays a self-similar trend across halo masses. Y. Zhou and J. Han~\cite{Zhou&Han25} further showed that the matching profiles obtained by decomposing the density field according to the depletion-radius boundary can also be universally described by the Einasto profile. Motivated by these results, we evaluate the universality of the halo-model ingredients extracted from depletion-radius catalogs, and assess the residual non-universality. Approximately universal descriptions reduce the need for explicit cosmology-dependent parametrizations of the ingredients and simplify halo-model calculations, thereby improving the model's applicability and extensibility. The residual departures also help us understand the sources and potential impact of systematic errors in the halo model.

Redefining the halo boundary affects halo demographics through two coupled channels. First, it reshapes the host--subhalo relation through halo exclusion. Candidate halos embedded within the depletion region of a more massive neighbor are reclassified as substructures and removed from the host catalog, leading to a sparser and less clustered halo field. Second, redefining the boundary reassigns the mass surrounding halos, so the corresponding halo profile and mass definition are modified consistently. By applying the analysis framework that incorporates both effects, we evaluate halo-model ingredients self-consistently using numerical simulations over a wide range of cosmologies.

This work constitutes the first paper of the HEDRA (\textbf{Halo modEl based on the Depletion RAdius}) project.  In Paper~II\cite{HEDRAII}, we use the fitting relations presented here directly to construct HEDRA across cosmologies and redshifts, and compare its clustering predictions with numerical simulations. %In the third paper, we will extend the model to reconstruct the matter distribution at the field level.

The paper is organized as follows. In Section~\ref{sec:simulation}, we describe the cosmological simulation suite and halo catalogs used in this work. In Section~\ref{sec:analysis}, we introduce a self-consistent analysis framework for halo demographics based on the depletion radius. In Section~\ref{sec:universality}, we present the approximate universality of halo demographics across redshifts and cosmologies, together with fitting functions for their use in HEDRA. In Section~\ref{sec:discussion}, we discuss open questions, possible improvements, and future applications of the depletion-radius-based framework. Finally, we summarize our main conclusions in Section~\ref{sec:summary}.

\section{Simulations and Halo Catalogs}
\label{sec:simulation}
\subsection{The \textsc{KUN} simulation suite}
\label{sec:kun_suite}
In this work, we use the \textsc{KUN} suite \cite{Chen2025Semulator1}, a set of cosmological $N$-body simulations developed for the CSST Cosmological Emulator program within the broader \textsc{Jiutian} simulation project \cite{Han2025Jiutian}. The suite consists of 129 high-resolution simulations (c0000--c0128), each corresponding to a distinct cosmological model. Together, they sample an eight-dimensional cosmological parameter space. The varied parameters are the baryon density $\Omega_{\rm b}$, the cold dark matter+baryon (hereafter, $cb$) density $\Omega_{\rm cb}\equiv\Omega_{\rm cdm}+\Omega_{\rm b}$, the Hubble parameter $H_0$, the scalar spectral index $n_s$, the primordial amplitude $A_s$, the dark-energy equation-of-state parameters $w_0$ and $w_a$, and the total neutrino mass $\sum m_\nu$. Their ranges are
\begin{equation}
\label{eq:parameter-space}
\begin{aligned}
\Omega_{\mathrm{b}} & \in[0.04, 0.06]\ , \\
\Omega_{\mathrm{cb}} & \in[0.24, 0.40]\ , \\
n_{\mathrm{s}} & \in[0.92, 1.00]\ , \\
H_0 & \in[60, 80]\ \mathrm{km\, s^{-1}\, Mpc^{-1}}\ , \\
A_{s} & \in[1.70, 2.50] \times 10^{-9}\ , \\
w_{0} & \in[-1.30, -0.70]\ , \\
w_{a} & \in[-0.50, 0.50]\ , \\
\sum m_{\nu} & \in [0.00, 0.30]\ \mathrm{eV}\ .
\end{aligned}
\end{equation}
%The total matter density is therefore $\Omega_{\rm m}=\Omega_{\rm cb}+\Omega_\nu$, with $\Omega_\nu$ determined by $\sum m_\nu$. 
These parameter ranges are designed to cover cosmological models relevant for current and near-future large-scale structure surveys. The effects of massive neutrinos are incorporated consistently in both the background expansion and the linear transfer functions used to generate the initial conditions, so that the suppression of structure growth associated with nonzero $\sum m_\nu$ is captured across the simulation suite \cite{Partmann2020neutrino,Heuschling2022neutrino}. Unless otherwise stated, references to ``matter'' throughout this paper, including its density, overdensity, power spectra, and linear variance, refer to the $cb$ component. 

Each simulation evolves $3072^{3}$ $cb$ particles in a periodic comoving box of side length $1\,h^{-1}\,\mathrm{Gpc}$, corresponding to a particle mass of a few times $10^{9}\,h^{-1}M_{\odot}$, depending on cosmology. %In this work, we use the halo catalogs and particle outputs associated with the $cb$ component. 
The mass and volume resolution allow us to identify halos robustly above roughly $10^{12}\,h^{-1}M_{\odot}$ and to measure clustering statistics over a broad range of scales. %The simulations provide outputs up to redshift $z=3$. In this work we use the snapshots at $z=0$, $0.5$, $1$, $2$, and $3$ to characterize the redshift evolution of halo statistics.

When illustrating cosmology-dependence, we focus on three representative simulations from the suite: c0000, c0018, and c0037. These correspond to the fiducial, high-$\sigma_8$, and low-$\sigma_8$ cases, respectively. Their cosmological parameters are listed in Table~\ref{tab:pars}.
\begin{table}[H]
\centering
\begin{tabular}{lccc}
\hline\hline
Parameter & c0000 & 0018 & 0037 \\
\hline
$\Omega_{\rm b}$              & 0.04898  & 0.05188  & 0.04844  \\
$\Omega_{\rm cdm}$            & 0.2607   & 0.3431   & 0.2141   \\
$\Omega_{\rm cb}$             & 0.3097   & 0.3950   & 0.2625   \\
$\Omega_{\rm m}$              & 0.3111   & 0.3968   & 0.2650   \\
$H_0$ [km\,s$^{-1}$\,Mpc$^{-1}$] & 67.66 & 79.38    & 61.56    \\
$n_s$                         & 0.9665   & 0.9325   & 0.9538   \\
$A_s$ [$\times 10^{-9}$]      & 2.105    & 2.325    & 1.913    \\
$w_0$                         & $-1.000$ & $-1.019$ & $-0.822$ \\
$w_a$                         & $0.000$  & $-0.469$ & $+0.172$ \\
$\sum m_\nu$ [eV]             & 0.060    & 0.103    & 0.089    \\
$\sigma_{8,\rm cb}(z=0)$      & 0.814    & 1.188    & 0.549    \\
\hline\hline
\end{tabular}
\caption{Cosmological parameters of the three representative \textsc{KUN} simulations used for illustration in this work. c0000 is the fiducial Planck 2018 $\Lambda$CDM cosmology. Relative to c0000, c0018 has a higher matter density and stronger clustering amplitude, while c0037 has a lower matter density and weaker clustering amplitude. Both c0018 and c0037 include dynamical dark energy. }
\label{tab:pars}
\end{table}
We refer the reader to the original CSST Emulator publications \cite{Chen2025Semulator1} for more details. %and the public data documentation\footnote{\protect\url{https://kunsimulation.readthedocs.io/en/latest/index.html}} for further technical details.

\subsection{Fiducial halo catalog}
In this work, the fiducial halo catalog is constructed with the halo finder \textsc{Rockstar} \cite{Behroozi2013rockstar} applied to the $cb$ particles. Halo masses in the fiducial catalog are specified by the virial mass $M_{\rm vir}$ \footnote{The virial mass $M_{\rm vir}$ defined in this paper corresponds to the \textsc{Rockstar} output $M_{\rm vir\_all}$, which includes all particles within $\Rvir$, rather than only the bound particles. }, given by the spherical-overdensity criterion in which the mean density enclosed within a sphere equals the threshold of G.~L. Bryan and M.~L. Norman~\cite{Bryan1998virialdefinition},
\begin{equation}
    \Delta_{\rm vir}(z) \equiv \frac{\rho_{\rm vir}(z)}{\rho_{\rm crit}(z)}
    =18\pi^2+82x-39x^2,
    \label{eq:virial_densityratio}
\end{equation}
where $x=\Omega_{\rm cb}(z)-1$. The radius of this sphere defines the virial radius $\Rvir$. Given the mass resolution of the simulations, we restrict the fiducial sample to halos with $M_{\rm vir}\geq10^{12}h^{-1}M_{\odot}$, corresponding to $\sim300$ particles per halo.

For a given halo mass definition $M$, we characterize halos by their peak height
\begin{equation}
    \nu(M,z)=\frac{\delta_{\rm c}}{\sigma_{\rm cb}(M,z)},
    \label{eq:peak_height}
\end{equation}
where $\sigma_{\rm cb}(M,z)$ is the rms fluctuation of the linear $cb$ density field smoothed on the Lagrangian scale $R_{\rm L}$ corresponding to mass $M$, with $M=(4\pi/3)\bar{\rho}_{\rm cb}(z=0)R_{\rm L}^3$. Note that, when considering cosmologies including massive neutrinos, the halo statistical properties are generally more universal when using the $cb$ field instead of the total matter field \cite{Ichiki2012mnu, Costanzi2013mnu1,Castorina2014mnu}. $\delta_{\rm c}$ is the linear spherical-collapse threshold. In this work, we adopt a time- and cosmology-independent $\delta_{\rm c}\approx1.686$.\footnote{Although the spherical-collapse threshold $\delta_{\rm c}$ depends weakly on redshift and cosmology, its variation has only a minor impact on our results over the cosmological parameter range considered here.}% provided by T. Kitayama and Y. Suto~\cite{Kitayama1996Semianalytic}. }

We also consider the depletion radius, $\Rid$, as a candidate halo boundary for the fiducial catalog. The depletion radius was introduced by M. Fong and J. Han~\cite{Fong2021depletionradius} and is defined as the location of the maximum mass inflow rate. This radius characterizes the scale at which the surrounding matter is most strongly depleted by the halo, and therefore provides a physically motivated candidate for defining the outer halo boundary.

When binned in halo mass, the ratio $\Rid/\Rvir$ is found to be nearly independent of halo virial mass~\cite{Fong2021depletionradius, Gao2023depletionradius}. Accordingly, we adopt
\begin{equation}
    \Rid \simeq 2 \Rvir,
    \label{eq:scaling_relation}
\end{equation}
as an approximate halo-by-halo proxy for the depletion radius. We refer to the catalog constructed using this depletion-radius proxy as the $\Rid$ catalog, in contrast to the fiducial \textsc{Rockstar} catalog based on the virial boundary. In Section~\ref{sec:exclusion}, we will use this radius as an exclusion boundary to construct the $\Rid$ catalog. More recent analysis has revealed a strong dependence of $\Rid/\Rvir$ on the halo growth rate~\cite{Zhou2026accretion}. Constructing halo catalogs that account for this dependence is left to future work.

\subsection{Analysis of halo density profiles}
\label{sec:density_profile}
To study the profile of $\Rid$-halos and establish the connection between the classical virial mass and the new mass definition, we measure spherically averaged density profiles in six logarithmically spaced bins of the virial mass spanning $10^{12}$--$10^{15}\,h^{-1}{\rm M}_\odot$. Our measurements cover $0.02<r/(h^{-1}{\rm Mpc})<10$ using 30 logarithmically spaced radial bins. To reduce the scatter from the mass spread within each $\Mvir$ bin and yield a reliable fit, the profiles are stacked after normalizing radii by the virial radius, $\Rvir$. Halos are identified from the full particle distribution, while density profiles are measured from a $1/64$ subsample of the particles.

We fit the one-halo-dominated region of stacked density profiles with the Einasto formula~\cite{einasto1965construction,einasto1969andromeda}
\begin{equation}
    \rho_{\rm ein}(r)=\rho_s
    \exp\left[
    -\frac{2}{\alpha}
    \left(
    \left(\frac{r}{r_s}\right)^\alpha-1
    \right)
    \right].
    \label{eq:Einast_profile}
\end{equation}
Here, $\rho_s$ and $r_s$ are the scale density and scale radius, and $\alpha$ is the shape parameter. The concentration is defined as $c\equiv \Rvir/r_s$.

We allow both the concentration $c$ and the shape parameter $\alpha$ to vary freely, and adopt $r_{\rm conv}<r<2\Rvir$ as the fitting range. The lower limit is set by the convergence radius, $r_{\rm conv}$, defined by the two-body relaxation criterion~\cite{Power2003convergence,Ludlow2019convergence}. The upper limit follows from our use of $\Rid\simeq2\Rvir$ as an approximate depletion-radius proxy. We do not extend the fit beyond $2\Rvir$, as these radii lie outside the adopted depletion boundary and are increasingly affected by the two-halo contribution from surrounding structures.

We impose two additional selection criteria on the fit sample. First, we retain only mass bins containing at least 2000 halos, as bootstrap tests show that the stacked-profile scatter falls below $5\%$ only for sufficiently large samples. Second, we exclude fits with $r_{\rm conv}/r_s>0.2$, ensuring that the radial interval $[r_{\rm conv},r_s]$ is sufficiently broad to break the $c$--$\alpha$ degeneracy. When $r_{\rm conv}\approx r_s$, the two parameters remain strongly degenerate throughout the fit range, as demonstrated in~\ref{app:degeneracy}. The remaining sample provides well-constrained measurements of $(c,\alpha)$ with which to study their dependence on halo mass, redshift, and cosmology. 

In practice, we fit the Einasto profile (Equation~\ref{eq:Einast_profile}) to the stacked profile in log space, with uncertainties propagated from the standard error of the mean and a floor of 0.02 dex to prevent the high signal-to-noise inner bins from dominating the fit.

\section{Self-consistent analysis framework for the $\Rid$-halo catalog}
\label{sec:analysis}
To calibrate the ingredients of HEDRA consistently, we first specify the halo population, profile, and mass definition used throughout the analysis. Extending the halo boundary affects both membership of the host catalog through exclusion and the assignment of surrounding matter to halos. We describe these two operations below and calibrate the Einasto relations required to determine the matching profiles and masses across cosmologies and redshifts. 

\subsection{Halo exclusion effect}
\label{sec:exclusion}
Halos are, by construction, spatially isolated objects. In practical halo-finding procedures, candidate halos are first identified and then processed to resolve overlaps between their boundaries, thereby establishing the host--subhalo hierarchy. As a result, the definition of the halo boundary directly determines the host--subhalo relation, and changing it can alter the statistical properties of the resulting catalog. For example, R. Garc{\'\i}a and E. Rozo~\cite{Garcia2019exclusion} and Y. Zhou and J. Han~\cite{Zhou&Han23} showed that, with the mass definition held fixed, varying the boundary and exclusion criteria modifies the HMF, HB, and the halo--halo correlation function. %This indicates that exclusion alone can alter halo demographics independently of mass assignment.

We apply the following criterion to the fiducial catalog to implement halo exclusion consistently with the $\Rid$ boundary:
\begin{equation}
    d_{\rm min} = R_{\rm id}(m_1) + R_{\rm id}(m_2),
\end{equation}
where $d_{\rm min}$ denotes the minimum separation allowed between a pair of halos with virial masses $m_1$ and $m_2$. For any pair separated by less than $d_{\rm min}$, we remove the less massive halo from the final $\Rid$ catalog. According to the dynamical interpretation of M. Fong et al.~\cite{Fong2022depletion}, $\Rid$ marks the transition between the inner accreting halo and the surrounding depleting region. This criterion enforces non-overlapping depletion regions for distinct host halos and removes substructures embedded within the accretion region of a more massive neighbor. Halos that are strongly stripped or dynamically suppressed by nearby massive halos often exhibit atypical statistical properties compared with those of isolated systems. This exclusion procedure accordingly yields a more physically motivated host-halo sample and may lead to more universal halo demographics.

\subsection{The matching profile and the matching mass}
In the conventional spherical overdensity (SO) algorithm, the halo mass is defined as the mass enclosed within a given boundary, with the associated profile truncated at that radius, in line with the spherical collapse model \cite{gunn1972SCmodel}. This simplicity, however, comes at the cost of neglecting the intrinsic asphericity and the growing outer envelope of realistic halos. Mass definitions incorporating particle dynamical information (e.g., \cite{Diemer2022dynamics1,Garcia2023redefinition}) alleviate this issue, naturally yielding an extended halo profile. However, such definitions increase the computational complexity of halo identification and may overlook the interaction between the halo and its local environment by focusing only on orbiting components.

From a complementary perspective, Y. Zhou and J. Han~\cite{Zhou&Han25} proposed a deconvolution method to determine the complete halo profile. % and the corresponding halo mass. 
The key idea is to represent the matter density field as a superposition of the contributions from all halo populations and a remaining diffuse component. For the density profile measured from the centers of a given halo population out to large scales, the inner region is dominated by the halo profile itself, while on large scales it becomes a mixture of the outer halo profile and other components. Solving for the contribution of each population in Fourier space yields its ``matching profile''. The matching profile isolates the component of the density field statistically associated with the target halo population, separating it from contributions associated with neighboring halos and the remaining diffuse component. Therefore, the mass enclosed in the matching profile, which we refer to as the matching mass, quantifies the overall contribution of that population to the cosmic density field, and may provide a physically motivated mass estimate that retains the complete outer envelope. % The details of the solution procedure and Fourier transform are given in Appendix~\ref{App:matching_profile}.

Notably, the matching profiles typically extend beyond the nominal halo boundary, reflecting two effects: the mass scatter induced by halo asphericity at fixed mass, and the association of material outside the boundary with the halo due to ongoing accretion and mergers. Specifically, Y. Zhou and J. Han~\cite{Zhou&Han25} found that, for the $\Rid$ catalog, these matching profiles are well described by the Einasto formula. The mass carried by the Einasto profile is then expressed as
\begin{align}
    M_{\rm ein} &\equiv \int_0^\infty 4\pi r^2\rho_{\rm ein}(r)\mathrm{d}r \nonumber\\
    &= \frac{4\pi\rho_{\rm s}r_{\rm s}^3}{\alpha}\left(\frac{\alpha}{2}\right)^{3/\alpha}\Gamma(3/\alpha){\rm exp}(2/\alpha), \label{eq:Einasto_total_mass}
\end{align}
where $\Gamma(x)$ is the gamma function and $\rho_s$ is determined by requiring that the Einasto profile encloses $\Mvir$ within $\Rvir$. Once the $c$--$\Mvir$ and $\alpha$--$\Mvir$ relations are specified, they provide the mapping from the measured virial-mass bins to the Einasto profiles and their associated matching masses. %Equation~\ref{eq:Einasto_total_mass} uniquely determines $M_{\rm ein}$ for a given $\Mvir$, and the Einasto profiles and corresponding matching masses follow a unified analytical form. 
Determining this mapping across cosmologies and redshifts requires models for the $c$--$\Mvir$ and $\alpha$--$\Mvir$ relations, which we calibrate in the following subsection.

\subsection{Einasto parameters in various cosmologies}
\label{sec:halo_profile}
%In this section, we calibrate the Einasto parameters $c$ and $\alpha$ as functions of virial mass, redshift, and cosmology using the \textsc{KUN} simulation suite, to determine the matching profile and matching mass $M_{\rm ein}$ across redshifts and cosmologies. 

Our concentration model is based on the $c$--$\Mvir$ relation proposed by B. Diemer and M. Joyce~\cite{Diemer19concentration} (hereafter, D19), with the $c_{\rm vir}$ calibration of T. Ishiyama et al.~\cite{Ishiyama2021uchuu}. The original D19 model is designed and calibrated in $\Lambda$CDM cosmologies, and does not fully capture the impact of dynamical dark energy on the concentration, as shown by D. L{\'o}pez-Cano et al.~\cite{Daniel22concentration}. To extend the model to dynamical dark-energy cosmologies, we modify the D19 concentration with the dynamical dark-energy correction proposed by K. Dolag et al.~\cite{Dolag04concentration}
\begin{equation}
    c = c_{\rm \Lambda}(\nu_{\rm vir}, \alpha_{\rm eff}, n_{\rm eff}) \frac{D(z_{\rm f})}{D_{\Lambda}(z_{\rm f})} \frac{D_{\Lambda}(z)}{D(z)},
    \label{eq:Dolag_correction}
\end{equation}
where $c_{\rm \Lambda}$ is the concentration predicted by the original D19 model, which depends on peak height $\nu_{\rm vir}$, the effective linear growth rate 
\begin{equation}
    \alpha_{\rm eff}(z)=-\frac{\mathrm{dln}D(z)}{\mathrm{dln}(1+z)},
    \label{eq:linear_growth_rate}
\end{equation}
and the effective slope of the power spectrum,
\begin{equation}
    n_{\rm eff}(R_{\rm L})=-2\left.\frac{\mathrm{dln}\sigma(R)}{\mathrm{dln}R}\right|_{R=\kappa R_{\rm L}}-3.
\end{equation}
Here, $\kappa=1.64$ follows the adopted calibration. $D(z)$ and $D_{\Lambda}(z)$ are the linear growth factors in the dark-energy model and its $\Lambda{\rm CDM}$ equivalent, respectively. $D(z_{\rm f})$ is the linear growth factor evaluated at the high reference redshift $z_{\rm f}$. We adopt $z_{\rm f}=4.5$, which yields the best performance against the simulation results. A similar prescription has also been adopted by A.~J. Mead et al.~\cite{Mead2021HMCODE} and S. Brieden et al.~\cite{Brieden25WHM}.
\begin{figure*}
	\includegraphics[width=\textwidth]{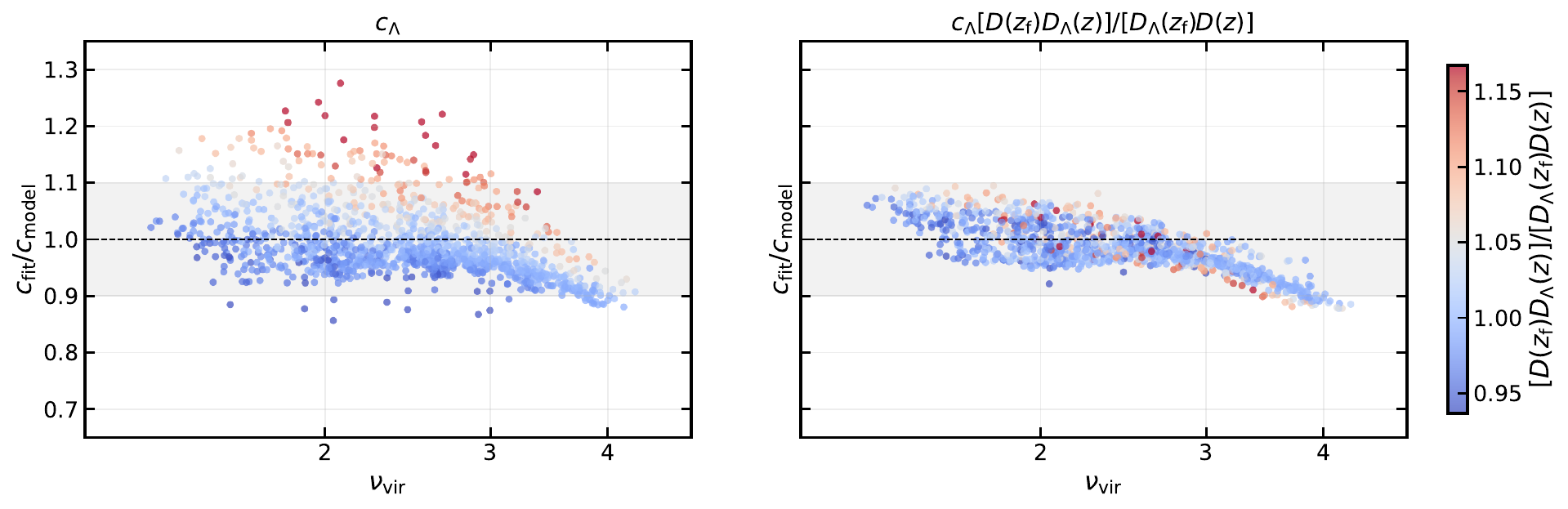}
    \caption{{Ratio of the best-fitting concentration to the model prediction, $c_{\rm fit}/c_{\rm model}$ as a function of peak height $\nu(\Mvir)$, obtained from all cosmologies and redshifts. Points show the best-fitting $c$ values obtained from Section~\ref{sec:density_profile}, color-coded by the multiplicative dark-energy correction in Equation~\ref{eq:Dolag_correction}. The gray shaded band indicates $\pm 10\%$ deviations. \textbf{Left panel}: predictions from the original D19 model. \textbf{Right panel}: predictions from the revised model (Equation~\ref{eq:Dolag_correction}), which includes the correction factor accounting for the dynamical dark energy.}}
    \label{fig:concentration_ishiyama21}
\end{figure*}

To assess the performance of our revised model, we compare the original D19 model and Equation~\ref{eq:Dolag_correction} against the best-fitting values of $c$ obtained in Section~\ref{sec:density_profile}, as shown in the left and right panels of Figure~\ref{fig:concentration_ishiyama21}, respectively. For the original D19 model, the deviations reach the $20-30\%$ level and show a clear dependence on the dark-energy model, especially at low $\nu$. These deviations indicate that the original D19 prescription does not fully capture the influence of the growth history on halo concentration in dynamical dark-energy cosmologies. With the dark-energy correction, the revised model performs better, achieving a typical accuracy of $\sim10\%$. In particular, the dark-energy dependence is significantly reduced. At the high-$\nu$ end, we observe a tilted residual of up to $\sim11\%$, which cannot be removed by our $\nu$-independent correction. We discuss several possible sources of uncertainty in the concentration model in Section~\ref{sec:discussion}.
\begin{figure}[H]
	\includegraphics[width=\columnwidth]{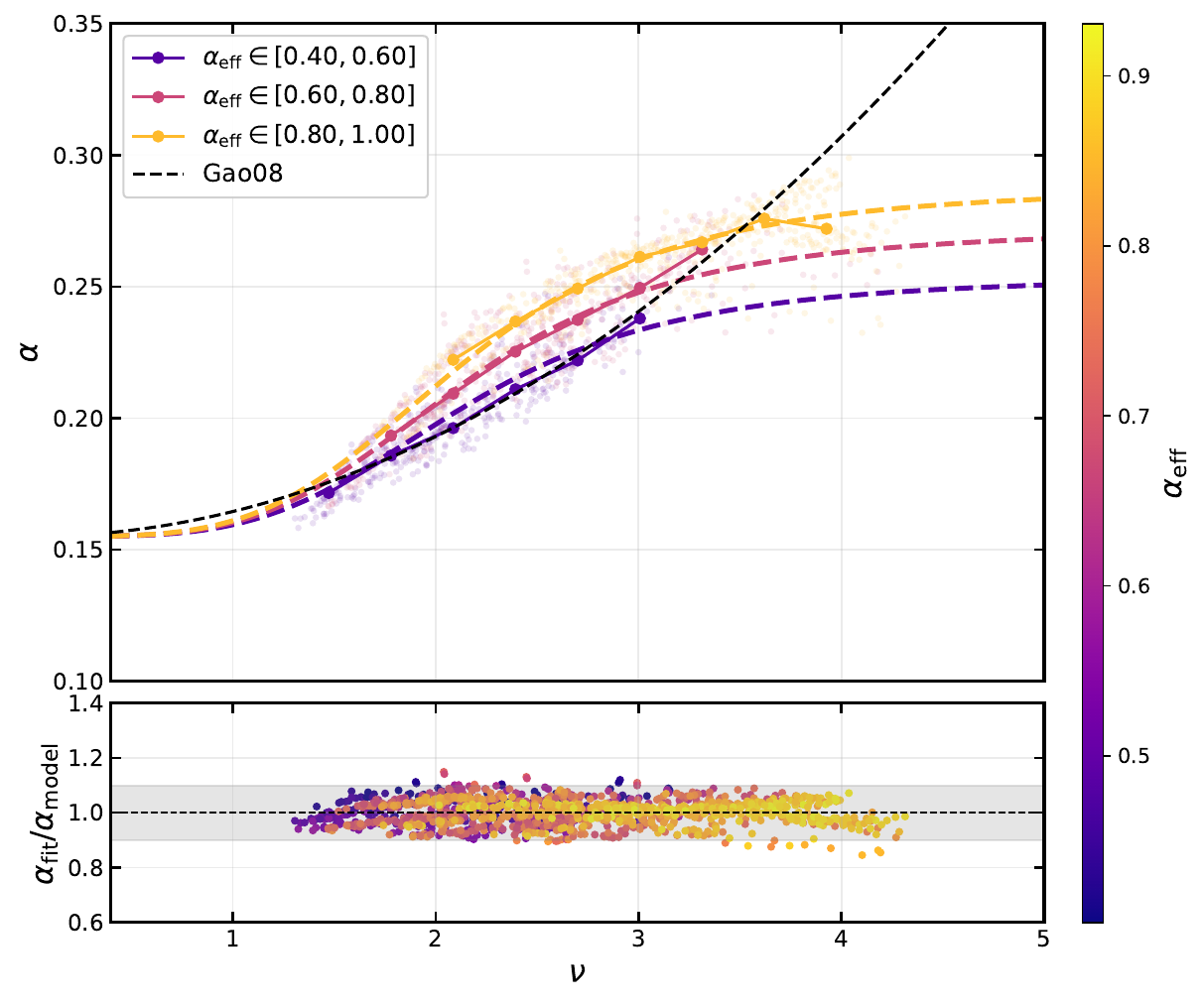}
    \caption{{Best-fitting shape parameter $\alpha$ as a function of peak height $\nu$, obtained from all cosmologies and redshifts. \textbf{Upper panel}: individual data points (dots) and binned medians (solid lines with filled circles) that are grouped into three bins of the effective linear growth rate $\alpha_{\rm eff}$: $[0.40,0.60]$ (purple), $[0.60,0.80]$ (pink), and $[0.80,1.00]$ (yellow). The color bar on the right indicates the continuous $\alpha_{\rm eff}$ value of each data point. Dashed curves show the corresponding model predictions evaluated at the median $\alpha_{\rm eff}$ of each bin. The dashed black curve shows the $\alpha-\nu$ relation proposed by L. Gao et al.~\cite{Gao08}. \textbf{Lower panel}: ratio of the fit $\alpha$ to the model prediction, $\alpha_{\rm fit}/\alpha_{\rm model}$. The gray shaded band indicates $\pm 10\%$ deviations.}}
    \label{fig:Einasto_alpha}
\end{figure}

For the shape parameter $\alpha$, we find that the widely used model proposed by L. Gao et al.~\cite{Gao08},
\begin{equation}
    \alpha_{\rm gao08} = 0.155 + 0.0095\nu^2,
    \label{eq:gao08}
\end{equation}
does not agree well with our fitting results. Equation~\ref{eq:gao08} predicts a continued increase with $\nu$, whereas our fitting results exhibit a flattening trend at the high-$\nu$ end. We therefore adopt a smooth step-like functional form:
\begin{equation}
    \alpha = 0.155+\frac{a_1\alpha_{\rm eff}^{0.5}}{\left[1+(\nu/a_2)^{-4}\right]},
    \label{eq:alpha_relation}
\end{equation}
where $a_1=0.141$ and $a_2=2.147$ are the best-fitting parameters, and $\alpha_{\rm eff}$ is the effective linear growth rate defined via Equation~\ref{eq:linear_growth_rate}. The dependence on $\alpha_{\rm eff}$ is motivated by the connection between halo profile curvature and mass accretion history~\cite{Ludlow2013accretion}. More rapidly assembling halos tend to have more curved density profiles and hence larger $\alpha$. The effective linear growth rate provides a cosmology- and redshift-dependent variable with which to describe this trend. As shown in Figure~\ref{fig:Einasto_alpha}, the best-fitting values of $\alpha$ obtained in Section~\ref{sec:density_profile} exhibit a clear dependence on $\alpha_{\rm eff}$. Modeling the $\alpha$--$\nu$ relation with Equation~\ref{eq:alpha_relation} yields residuals at the $\sim10\%$ level, a clear improvement over Equation~\ref{eq:gao08} across a wide range of cosmologies and redshifts.

\begin{figure*}
	\includegraphics[width=\textwidth]{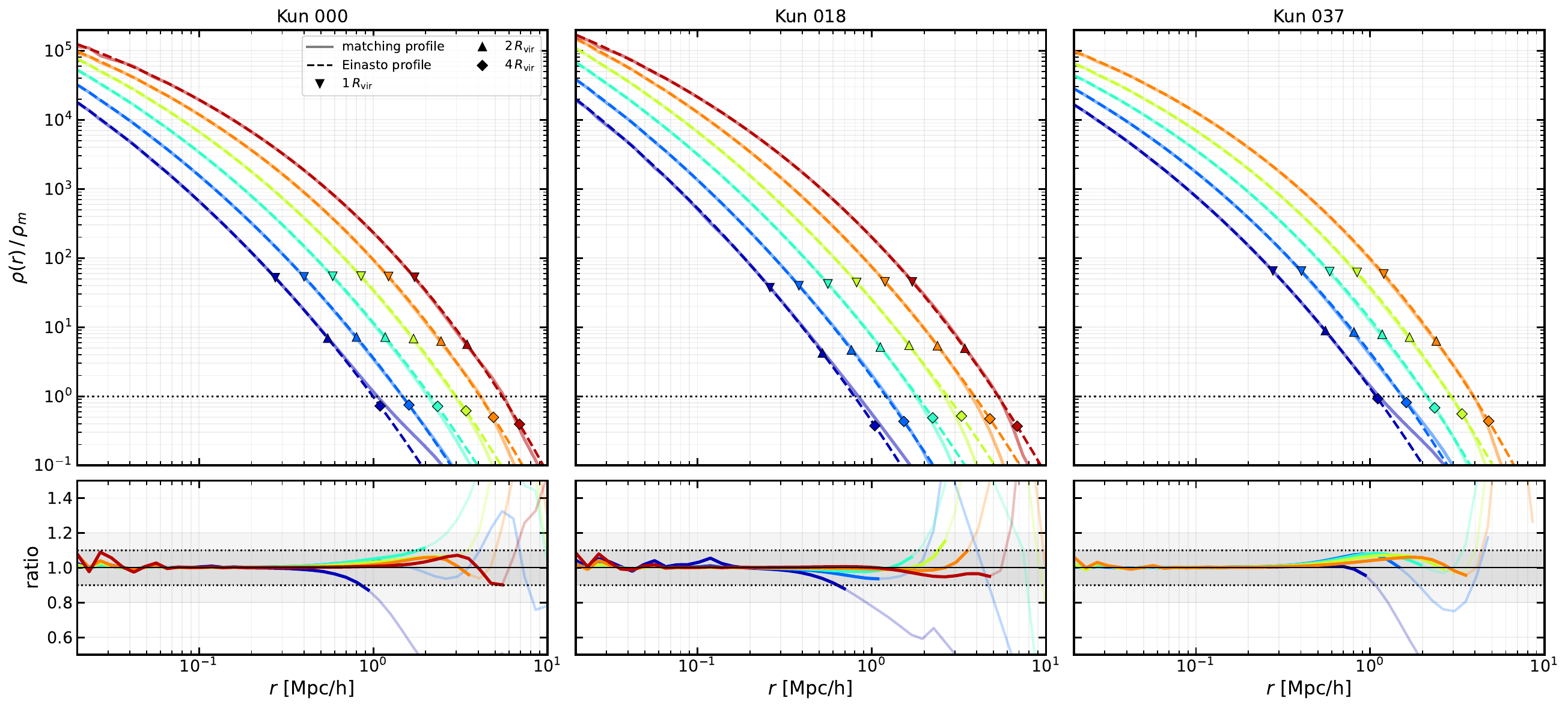}
    \caption{{Comparison of the matching profiles deconvolved from the density field and the predicted Einasto profiles. Three columns show the profiles for c0000, c0018, and c0037 at $z=0.5$. \textbf{Upper panels}: The matching profiles (solid) and the predicted Einasto profiles (dashed) are color-coded by virial mass, ranging from $10^{12}$ to $10^{15}\,h^{-1}{\rm M}_\odot$. Downward triangles, upward triangles, and diamonds mark the locations of $\Rvir$, $2\Rvir$, and $4\Rvir$, respectively. The dotted lines indicate $\rho=\rho_{\rm m}$. \textbf{Lower panels}: The ratio of the predicted Einasto profiles to the matching profiles. The transparent part of each curve indicates that the density has dropped below the mean matter density $\rho_{\rm m}$.}}
    \label{fig:matching_profiles}
\end{figure*}

To validate our parameter models, we use $c$ and $\alpha$ obtained from Equations~\ref{eq:Dolag_correction} and~\ref{eq:alpha_relation} to predict matching profiles and compare them with those extracted from the simulations. We obtain the real-space matching profiles by extrapolating the $k$-space matching profiles to low and high $k$ and inverse-transforming them into real space, following the prescription of Y. Zhou and J. Han~\cite{Zhou&Han25}. %Appendix~\ref{App:matching_profile}. 
Figure~\ref{fig:matching_profiles} shows the comparison for different cosmologies at $z=0.5$. The Einasto predictions agree with the matching profiles at $r\lesssim0.5\mpch$ by construction, since the $k$-space profiles are extrapolated with the Einasto form at $k>2\kmpch$. Outside $\Rvir$, the Einasto profiles describe the matching profiles at the $\sim10\%$ level until the density falls below the mean matter density of the Universe. On larger scales, the two-halo term dominates the total density profile, and the one-halo contribution becomes negligible. These results support the use of the calibrated Einasto relations to model the matching profiles and assign the corresponding masses across cosmologies and redshifts.

\begin{figure}[H]
	\includegraphics[width=\columnwidth]{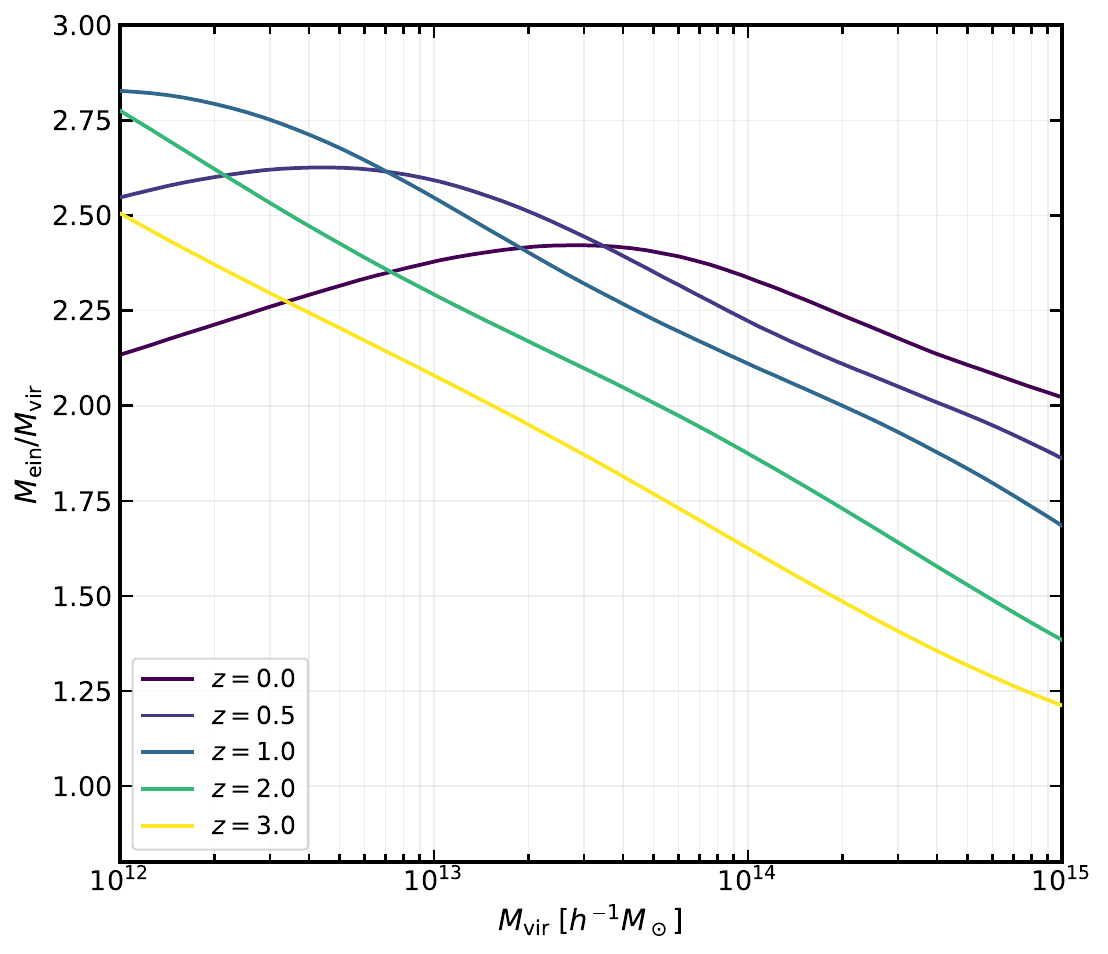}
    \caption{{Ratio of the Einasto mass to the virial mass, $\Mein/\Mvir$, for the fiducial c0000 cosmology. Colored curves show predictions from Equation~\ref{eq:Einasto_total_mass} at the redshifts indicated in the legend.}}
    \label{fig:Einasto_mass}
\end{figure}

For illustration, we show the ratio $\Mein/\Mvir$ computed from our model for c0000 in Figure~\ref{fig:Einasto_mass}. The ratio $\Mein/\Mvir$ typically ranges from 1.2 to 2.8 and can vary non-monotonically with mass, reflecting the combined mass dependence of $c$ and $\alpha$ at a given cosmology and redshift.

\subsection{Summary of the self-consistent analysis framework}
\label{sec:analysis_framework}
Based on the above discussion, our self-consistent analysis framework can be summarized as follows:
\begin{enumerate}
    \item Prune the \textsc{Rockstar} host-halo catalog by applying the exclusion criterion based on $\Rid$, as described in Section~\ref{sec:exclusion};
    \item Divide the resulting catalog into bins in $\Mvir$;
    \item Convert the $\Mvir$ of each bin into $\Mein$, and compute the corresponding $\nuein=\delta_{\rm c}/\sigma(\Mein)$.
\end{enumerate}
This procedure fixes the halo population and mass assignment used for all subsequent demographic measurements. Together with the calibrated Einasto relations, it provides a common basis for constructing the HEDRA ingredients. In the next section, we examine these demographics across cosmologies and redshifts under this framework.

\section{Halo demographics: approximate universality and fitting functions}
\label{sec:universality}
We now apply the self-consistent analysis framework to the \textsc{KUN} simulation suite and quantify the approximate universality and fitting accuracy of the halo mass function, halo bias, and reduced halo--halo correlation function. The resulting descriptions provide the demographic ingredients for HEDRA under the catalog and mass-assignment conventions established above.

\subsection{Halo mass function}
\label{sec:HMF}
The halo mass function (HMF), $\bar{n}(m)$, gives the number density of halos per unit mass. It is commonly expressed in terms of the multiplicity function $f(\nu)$, defined by
\begin{equation}
    \frac{M}{\bar{\rho}_{\rm cb}}\bar{n}(M)\ud M=f(\nu)\frac{\ud \nu}{\nu},
    \label{eq:HMF}
\end{equation}
where $\bar{\rho}_{\rm cb}$ is the mean density of the $cb$ component.

We measure $f(\nu)$ for the $\Rid$ catalog using the \textsc{KUN} simulation suite at five redshifts, $z=0$, $0.5$, $1$, $2$, and $3$. For each simulation, halos are first grouped into bins of width $\Delta\log_{10}\Mvir=0.1$ over $10^{12}<\Mvir/[\msunh]<10^{15}$. The representative $\Mvir$ of each bin is then converted into $\Mein$, and the measurements are expressed in the $f(\nuein)$--$\nuein$ plane. We divide the volume of each simulation into 27 subvolumes to estimate the statistical uncertainty of the HMF, $\sigma_{\bar n}$. Mass bins with $\sigma_{\bar n}/\bar n>1$ are discarded from the analysis to ensure statistical robustness. 

To quantify universality in a model-free way, we first construct the full-data median relation, $f_{\rm med}^{\rm all}(\nu)$, by binning all measurements in $\nu$ and interpolating the median values. We then use two complementary metrics. The first is the RMS fractional deviation from the median relation, denoted by $\mathrm{RMS}_{\rm med}$, which measures the overall fractional scatter across cosmologies and redshifts. The second is $f_{5\%}$, defined as the fraction of measurements whose $1\sigma$ uncertainty intervals overlap the $\pm5\%$ band around the median relation. This metric quantifies consistency with the median relation at the $5\%$ level while accounting for statistical uncertainties. We also compare the per-redshift median relations with the full-data median to identify systematic redshift dependence.

\begin{figure*}
	\includegraphics[width=\textwidth]{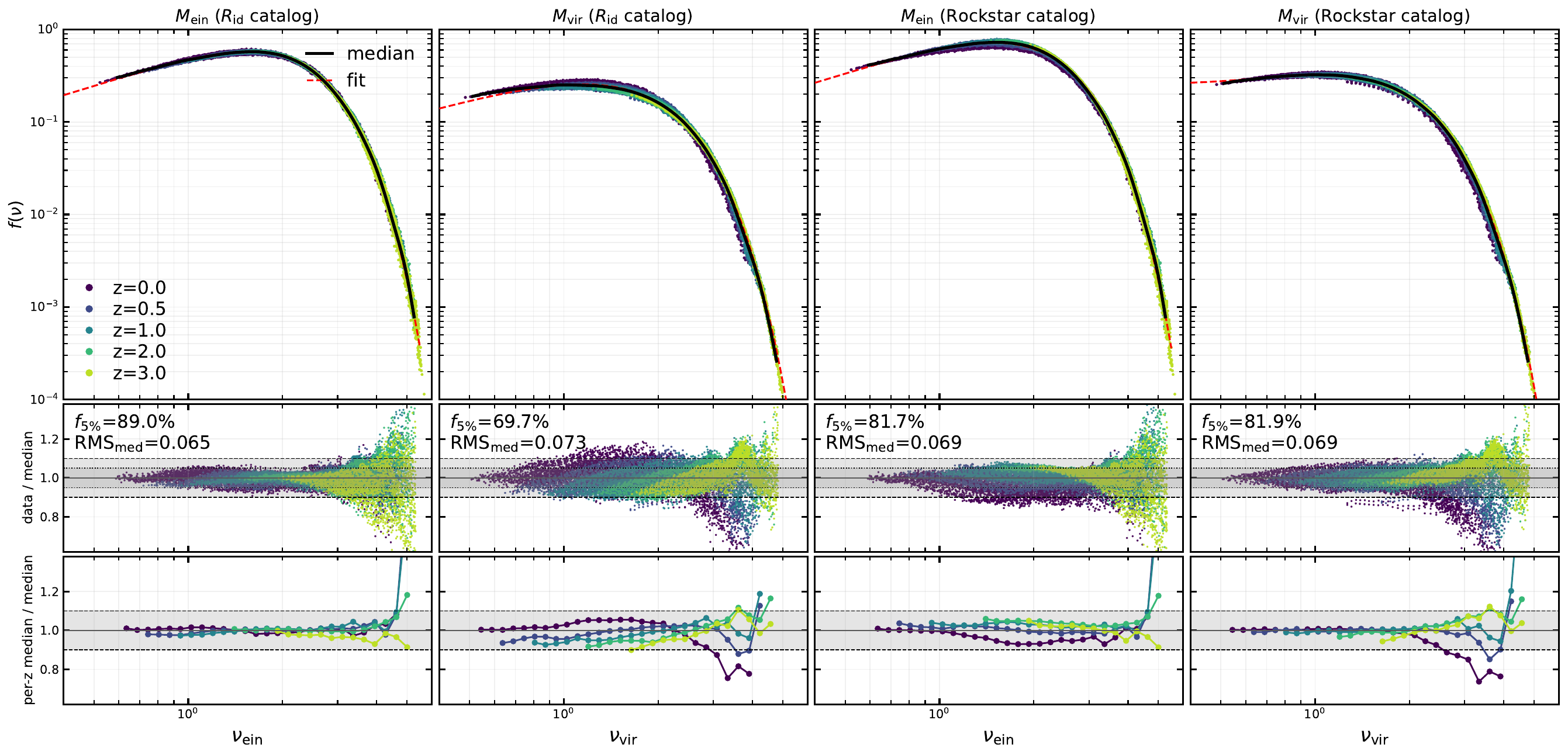}
    \caption{{Multiplicity function $f(\nu)$ measured from the \textsc{KUN} simulation suite for different halo-catalog and mass-definition combinations. Each column corresponds to a given combination. \textbf{Top row:} $f(\nu)$ as a function of peak height $\nu$, with data points color-coded by redshift and the full-data $\nu$-binned median shown by the solid black curve. The two universality metrics, $\mathrm{RMS}_{\rm med}$ and $f_{5\%}$, are indicated in each panel. \textbf{Middle row:} ratio of data points to the full-data median, $f(\nu)/f_{\rm med}^{\rm all}(\nu)$. Gray shaded bands mark the $\pm5\%$ and $\pm10\%$ regions. \textbf{Bottom row:} ratio of the per-redshift median to the full-data median, highlighting residual redshift dependence.}}
    \label{fig:universal_masscatalog}
\end{figure*}

The left panel of Figure~\ref{fig:universal_masscatalog} shows the multiplicity functions obtained from the $\Rid$ catalog with the Einasto mass $\Mein$. We omit the error bars for clarity. The overall scatter around the median is $\lesssim10\%$ for $\nu<3$ and rises to about $20\%$ for $3\leq\nu<4$ and $40\%$ for $4\leq\nu<5$. We find $\mathrm{RMS}_{\rm med}=6.5\%$, indicating a relatively small overall scatter across cosmologies and redshifts, and $f_{5\%}=89\%$, showing that most measurements are consistent with the median relation at the $5\%$ level once statistical uncertainties are taken into account. The per-redshift medians agree with the full-data median to within $\sim10\%$ for $\nu<4$, with larger deviations only toward the highest-$\nu$ end. Together, these results indicate that the combination of the $\Rid$ catalog and the Einasto mass $\Mein$ yields a nearly universal HMF. 

To model the universal trend, we fit the data points from all simulations and all snapshots with a four-parameter function
\begin{equation}
    f(\nu)=A\sqrt{\frac{2a}{\pi}}\nu [1+C\nu^{-2p}]e^{-\frac{a\nu^2}{2}},
    \label{eq:MF_DHM}
\end{equation}
where the best-fitting parameters are $A=0.693$, $a=0.711$,
$C=0.444$, and $p=-0.761$. This form is similar to those proposed by M.~S. Warren et al.~\cite{Warren2006HMF} and J. Tinker et al.~\cite{Tinker2008nouHMF}, but is ultimately based on the expressions of R.~K. Sheth and G. Tormen~\cite{sheth1999large} and R.~K. Sheth and G. Tormen~\cite{Sheth2002ST}. The resulting fit has an overall RMS fractional residual of
$\sim7\%$, with deviations typically within $5\%$ for $\nu<3$ and increasing to $\sim20$--$40\%$ at higher $\nu$.

Previous studies have shown that the HMF can depend strongly on redshift and cosmology under conventional SO mass definitions. Our measurements show that the SO mass definitions considered here in the \textsc{Rockstar} catalog exhibit larger departures from universality than the $\Rid$--$\Mein$ combination, as shown in~\ref{app:SO_universality}.

Two changes introduced by the $\Rid$--$\Mein$ prescription may contribute to this improvement. First, the Einasto mass $\Mein$ depends explicitly on the profile parameters $c$ and $\alpha$, whose cosmology and redshift dependences are modeled through Equations~\ref{eq:Dolag_correction} and~\ref{eq:alpha_relation}. In this sense, part of the apparent non-universality of the HMF is absorbed into the mass assignment itself. This interpretation is consistent with previous attempts to parameterize HMF non-universality using quantities such as $n_{\rm eff}$ and $\alpha_{\rm eff}$~\cite{Ondaro-Mallea2022nouHMF,Gavas2023nouHMF,Castro2023nouHMF}, as well as recent deep-learning studies suggesting that late-time growth history carries information about HMF non-universality~\cite{Guo2024universality}. Second, the $\Rid$-based exclusion criterion modifies the host-halo catalog by removing halos embedded within the accretion regions of more massive neighbors, whose evolution and statistical properties generally differ from those of isolated halos.
%Our results suggest that the $\Rid$-$\Mein$ combination provides a promising route toward reducing the non-universality of HMF. First, the Einasto mass $\Mein$ depends explicitly on the profile parameters $c$ and $\alpha$, whose cosmology and redshift dependences are modeled through Equations~\ref{eq:Dolag_correction} and~\ref{eq:alpha_relation}. In this sense, part of the apparent non-universality of the HMF is absorbed into the mass assignment itself. This interpretation is consistent with previous attempts to parameterize HMF non-universality using quantities such as $n_{\rm eff}$ and $\alpha_{\rm eff}$~\cite{Ondaro-Mallea2022nouHMF,Gavas2023nouHMF, Castro2023nouHMF}, as well as recent deep-learning studies suggesting that late-time growth history carries information about HMF non-universality~\cite{Guo2024universality}. Second, the $\Rid$-based exclusion criterion modifies the host-halo catalog by removing halos embedded within the accretion regions of more massive neighbors, whose evolution and statistical properties generally differ from those of isolated halos. In fact, these two effects are tightly coupled: neither mass reassignment nor halo exclusion alone is sufficient to achieve the level of universality obtained in the self-consistent $\Rid$-$\Mein$ combination.

To examine the roles of halo exclusion and mass reassignment, we compare four combinations of halo catalog and mass definition in Figure~\ref{fig:universal_masscatalog}. In addition to the $\Rid$ catalog with $\Mein$, we consider the $\Rid$ catalog with $\Mvir$, the \textsc{Rockstar} catalog with $\Mein$, and the \textsc{Rockstar} catalog with $\Mvir$. The $\Rid$ catalog with $\Mvir$ isolates the effect of changing the exclusion boundary without applying the Einasto mass reassignment, while the \textsc{Rockstar} catalog with $\Mein$ isolates the effect of mass reassignment without changing the host-halo catalog.

For the $\Rid$ catalog with $M_{\rm vir}$, the multiplicity functions exhibit substantial scatter at fixed redshift and clear offsets between the redshift medians, especially at $\nu>2$. The \textsc{Rockstar} catalog with $\Mein$ performs better, with a scatter of roughly $15\%$ for $\nu<3$, and the scatter rises to about $40\%$ at $\nu>3$. The \textsc{Rockstar} catalog with $\Mvir$ is the most universal case among the three alternatives according to $\mathrm{RMS}_{\rm med}$ and $f_{5\%}$, consistent with previous findings that virial mass definitions can be relatively close to universal. Nevertheless, it exhibits $>10\%$ scatter at $\nu<2$ and $\sim20\%$--$40\%$ scatter at $\nu>2$, together with redshift-dependent median offsets reaching about $30\%$ at high $\nu$. These comparisons show that halo exclusion and mass reassignment are intrinsically coupled: neither ingredient alone is sufficient to recover the level of universality achieved by the self-consistent $\Rid$--$\Mein$ combination.

The largest departures occur at the high-$\nu$ end, where halos
are rare and their abundances are measured with larger statistical
uncertainties in a finite simulation volume. These uncertainties
contribute to the increased scatter around the median relation.
Previous studies have also found more pronounced departures from
HMF universality at high peak height
\cite{Tinker2008nouHMF,Bhattacharya2011nouHMF}, suggesting that residual cosmology and redshift dependence may also contribute to the observed deviations.

In summary, when halo exclusion and mass reassignment are treated self-consistently, the HMF of the $\Rid$ catalog is nearly universal. Across the cosmologies and redshifts studied here, a universal fitting formula describes the multiplicity function to approximately $7\%$. This fitting function is used as the halo-abundance prescription for HEDRA.

\subsection{Halo bias}
\label{sec:halo_bias}
We estimate the large-scale halo bias from the ratio of the halo--matter to the matter--matter power spectra, $b_{\rm hm}=P_{\rm hm}(k)/P_{\rm mm}(k)$, over $0.01<k<0.1h{\rm Mpc}^{-1}$. For statistical robustness, we retain only mass bins containing more than 400 halos. The representative $\Mvir$ of each bin is converted to $\Mein$, and the bias is therefore examined as a function of $\nuein=\delta_{\rm c}/\sigma(\Mein)$. For simulations with Gaussian initial conditions and fixed amplitudes, the variance of the shell-averaged halo--matter power spectrum can be used to estimate the bias variance \cite{P_error1, P_error2},
\begin{equation}
    \left(\frac{\sigma_{\rm P_{\rm  hm}}}{P_{\rm mm}}\right)^2\equiv\sigma^2_{b}=\frac{1}{N_k}\left(2b^2+\frac{1}{\bar{n}P_{\rm mm}}\right),
    \label{eq:b_error}
\end{equation}
where $N_{k}$ is the number of modes in the bin centered at $k$. We use Equation~\ref{eq:b_error} to estimate the statistical error of each data point. Following the HMF analysis, we construct the full-data and
per-redshift median bias relations and use $\mathrm{RMS}_{\rm med}$ and $f_{5\%}$ to quantify universality.

\begin{figure}[H]
	\includegraphics[width=\columnwidth]{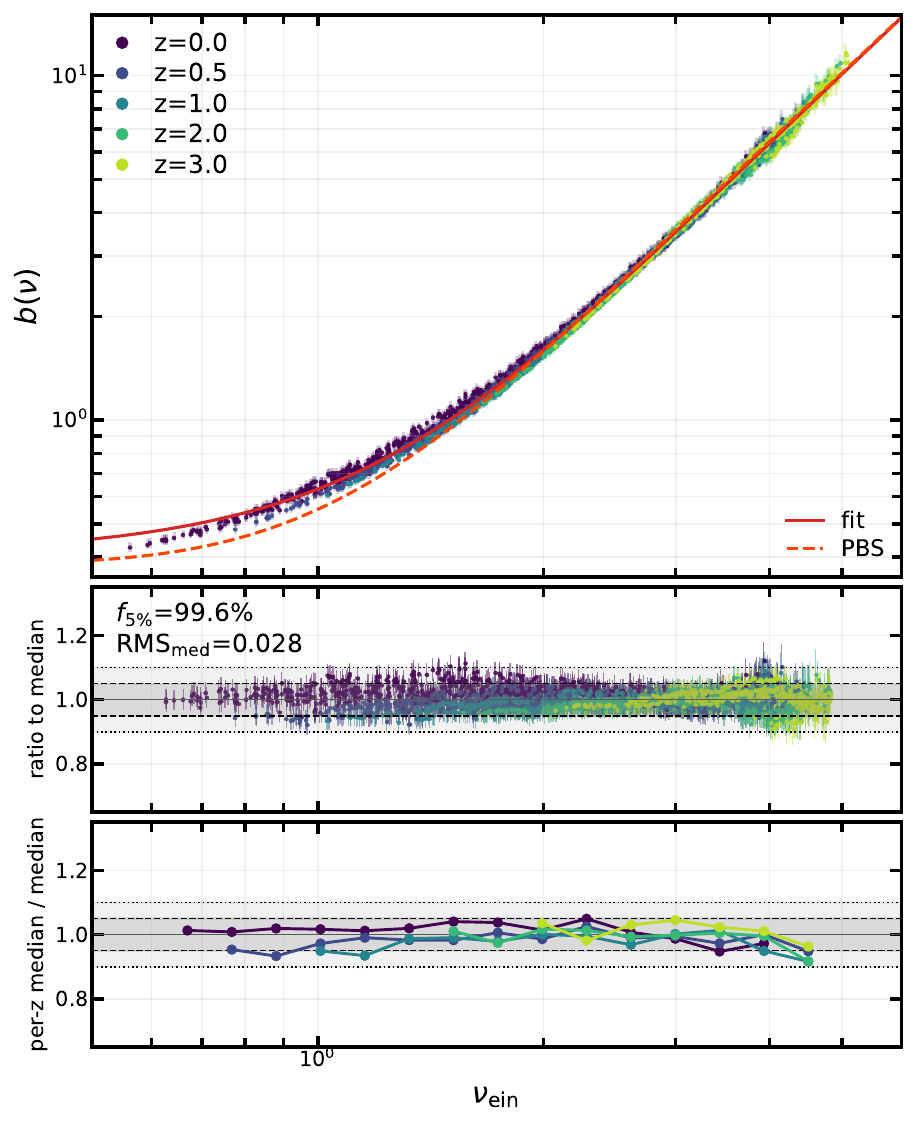}
    \caption{{\textbf{Top panel}: Halo bias of the $\Rid$ catalog as a function of peak height. Data points with error bars (Equation~\ref{eq:b_error}) show the bias measured from simulations, color-coded by redshift. Curves show the fit (solid red) and the PBS prediction (dashed orange). \textbf{Middle panel}: ratio of individual measurements to the full-data median. Gray shaded bands mark the $\pm5\%$ and $\pm10\%$ regions. \textbf{Bottom panel}: ratio of the per-redshift median to the full-data median.}}
    \label{fig:universal_bias}
\end{figure}

The measured bias is shown in Figure~\ref{fig:universal_bias}. Across the full set of cosmologies and redshifts, the measurements follow a nearly universal relation when expressed in terms of $\nu(\Mein)$. The measurements cluster tightly around the median relation, with $\mathrm{RMS}_{\rm med}=2.8\%$. After accounting for statistical uncertainties, nearly all measurements are consistent with the $\pm5\%$ band, yielding $f_{5\%}=99.1\%$. The per-redshift medians agree with the full-data median to within $10\%$, although a weak redshift dependence remains at the low-$\nu$ end.

In the PBS framework \cite{Mo1996PBS,Sheth2001PBS}, the form of linear bias can be derived from the HMF
\begin{equation}
    b_{\rm PBS}(\nu) = 1-\frac{1}{\delta_{\rm c}}\left[\frac{\ud{\rm ln}f(\nu)}{\ud{\rm ln}\nu}\right].
\end{equation}
For a universal HMF form given in Equation~\ref{eq:MF_DHM}, the corresponding PBS prediction becomes
\begin{equation}
    b(\nu)=1+\frac{1}{\delta_{\rm c}}\left[a\nu^2-1+\frac{2pC}{C+\nu^{2p}}\right]. \label{eq:bias_PBS}
\end{equation}
As shown in Figure~\ref{fig:universal_bias}, the PBS prediction agrees with the data points at the high-$\nu$ end but deviates significantly for $\nu<2$. The breakdown of the PBS prediction has been reported in previous works (e.g., \cite{Tinker2010bias, Li2016PBSbreaking}). Even when the HMF itself is well modeled, the PBS framework does not
always yield accurate halo-bias predictions. For instance, the Euclid Collaboration~\cite{Castro2023nouHMF} modeled the cosmology dependence of the HMF with quoted percent-level accuracy. However, using this HMF model, the Euclid Collaboration~\cite{Euclid2024bias} found that the PBS bias still exhibits a residual cosmology dependence, which they attributed to the imperfect correspondence between the initial Lagrangian regions and the final collapsed structures. Consider these complications, we fit the bias measurements using Equation~\ref{eq:bias_PBS}, allowing its parameters to vary independently of those in the HMF fit. The best-fitting parameters are $a=0.716$, $p=-0.950$, and $C=0.218$. The fit, shown by the red curve in Figure~\ref{fig:universal_bias}, reproduces the measurements at the $\sim5\%$ level.

In the classical EPS+PBS framework, the universality of halo bias
follows from that of the HMF. Our measurements, however, show that
halo bias remains approximately universal across different mass
definitions, whereas HMF universality depends more strongly on
the adopted definition. The bias relations for the SO definitions
are shown in~\ref{app:HB_SOmasses}. The $\Rid$ catalog does not
yield the tightest bias universality according to
$\mathrm{RMS}_{\rm med}$ and $f_{5\%}$. Together with the departure
from the PBS prediction, these results suggest that the approximate
universalities of the HMF and halo bias may have different physical
origins. A mass definition that improves HMF universality therefore
does not necessarily improve bias universality.

According to Equation~\ref{eq:b_error}, the fractional bias
uncertainty increases as $b^2\bar{n}$ decreases. At high $\nu$,
the exponential decline in halo abundance outweighs the
power-law increase in bias, so increased scatter in the
measurements at the high-$\nu$ end is expected. At the low-$\nu$
end, however, the residuals also exhibit a weak redshift
dependence, with larger deviations at low redshift. One possible
contribution to these low-redshift residuals is the increasing
importance of next-to-leading-order (NLO) bias terms over the
finite wavenumber range used in the
measurement~\cite{Desjacques2018bias}. The ratio
$P_{\rm hm}/P_{\rm mm}$ approaches the linear bias $b_1$ on
sufficiently large scales, but can receive corrections involving
the nonlinear local bias $b_2$ and tidal bias $b_{s^2}$ on smaller
scales. These corrections become more important toward low
redshift and can introduce cosmology dependence that is not
fully captured by peak height, potentially contributing to the
observed residual trends.

In summary, the halo bias of the $\Rid$ catalog admits a nearly
universal description, with weak residual cosmology and redshift
dependence. Equation~\ref{eq:bias_PBS}, with the refitted parameters,
describes the measurements at the $\sim5\%$ level and is used
as the halo-bias prescription for HEDRA.

\subsection{Reduced halo--halo correlation function}
In this work, we define the reduced halo--halo correlation function $\hat{\xi}(r)$ as
\begin{equation}
    \hat{\xi}(r) = \frac{\xi_{\rm hh}(r|m_1,m_2)}{b(m_1)b(m_2)},
\end{equation}
where $\xi_{\rm hh}(r|m_1,m_2)$ is the halo--halo correlation function of two populations with masses $m_1$ and $m_2$, and $b(m_1)b(m_2)$ is estimated from $\xi_{\rm hh}(r|m_1,m_2)/\xi_{\rm lin}(r)$ for $r>5\mpch$. We measure the correlation functions over $0.5<r/[\mpch]<20$, covering the halo-exclusion scale and the transition to large-scale clustering. Halos are divided into mass bins, and cross-correlations between different bins are measured at each redshift. Halo exclusion suppresses pairs
below the minimum allowed separation, while the reduced correlation function approaches the matter correlation function on large scales.

\begin{figure*}
	\includegraphics[width=\textwidth]{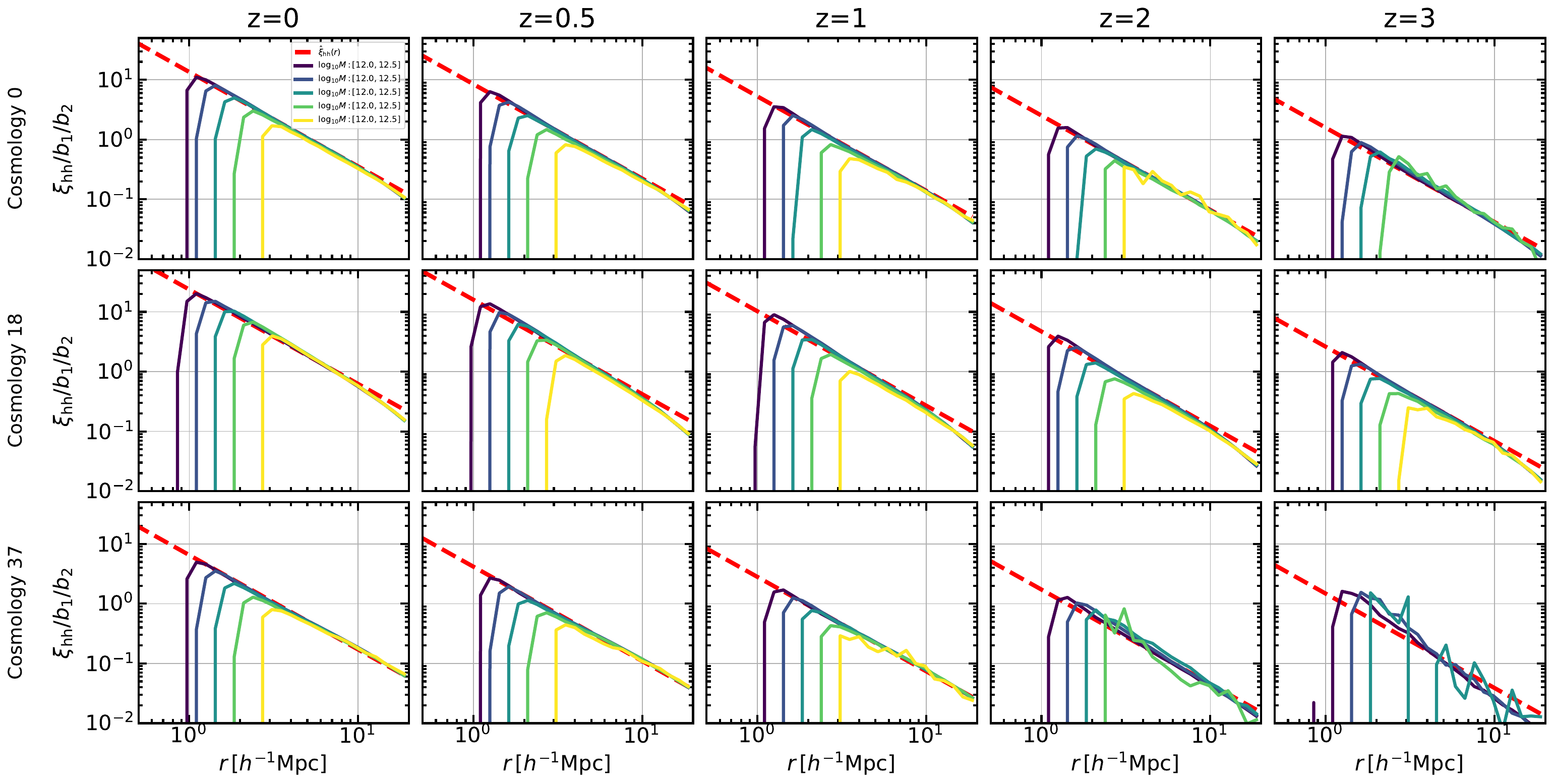}
    \caption{{Reduced halo--halo correlation function measured from simulations for different cosmologies and redshifts. Solid colored curves show the reduced halo--halo correlation function between the reference mass bin $\log_{10}[m_1/(\msunh)]\in[12.0,12.5]$, and the mass bins $m_2$ indicated in the legend, while the dashed red line denotes the reduced halo--halo correlation function computed from Equation~\ref{eq:reduced_xihh_model}.}}
    \label{fig:universal_reduced_xihh}
\end{figure*}

Figure~\ref{fig:universal_reduced_xihh} presents the reduced halo--halo correlation function with $\log_{10}[m_1/({\msunh})]\in[12.0,12.5]$ and $\log_{10}[m_2/({\msunh})]$ indicated in the legend. For reference, we also show the universal reduced halo--halo correlation function proposed by Y. Zhou and J. Han~\cite{Zhou&Han23},
\begin{equation}
    \hat{\xi}(r) = A_{\rm hh}\left(\frac{r}{r_{\rm t}}\right)^{-\gamma},
    \label{eq:reduced_xihh_model}
\end{equation}
where $r_{\rm t}=8\mpch$, $\gamma=1.58$, and $A_{\rm hh}=\xi_{\rm lin}(r_{\rm t})$. This normalization matches the power-law model to the linear
correlation function at $r_{\rm t}$. Across the halo masses,
cosmologies, and redshifts examined here, the measured reduced
correlations closely follow Equation~\ref{eq:reduced_xihh_model}
from the exclusion scale to $\sim10\mpch$. On larger scales,
they depart from the power law and approach the perturbation-theory prediction.

Y. Zhou and J. Han~\cite{Zhou&Han23} found noticeable departures
from universality on intermediate scales in the $\Rvir$ catalog.
Some halos contributing to these departures are removed from
the host catalog when the boundary is extended to $\Rid$,
suggesting that their spatial distribution differs from that
of isolated halos. This distinction has a natural dynamical interpretation:
these objects lie within the accretion regions of more massive hosts and tend to fall toward their centers, rather than evolving as isolated halos.

As shown in Figure~\ref{fig:universal_reduced_xihh}, we find more pronounced departures from the power law for pairs of low-mass halos, as well as residual cosmology and redshift dependence in the reduced correlation function. These results indicate that a universal power law provides only an approximate description of quasi-linear clustering. On large scales, the measured reduced correlation functions also depart from the power law as they approach the perturbation-theory prediction. A more detailed description of halo--halo clustering may therefore require higher-order perturbation theory. For the present purpose, joining the universal power law to the perturbation-theory correlation function provides a convenient approximation that describes quasi-linear halo--halo clustering at the $\sim10\%$ level and enables the application of HEDRA across cosmologies and redshifts.

%For larger halo boundaries, one might expect the universality of the reduced halo--halo correlation function to be preserved: the truncation scale would simply shift to larger radii while the shape of the reduced halo--halo correlation function remains unchanged. Judging from the universality of the reduced halo--halo correlation function alone, adopting a larger boundary would therefore appear methodologically robust. However, Y. Zhou and J. Han~\cite{Zhou&Han25} explored matching profiles defined with larger boundaries and found that they do not exhibit a universal form. This indicates that simply enlarging the boundary does not automatically lead to a more universal description of halo properties.

\section{Uncertainties of mass and radius estimation}
\label{sec:discussion}

The profile and boundary prescriptions adopted in this work provide opportunities for further improvement. At fixed $\Mvir$, the Einasto mass is determined by the concentration $c$ and shape parameter $\alpha$ through Equation~\ref{eq:Einasto_total_mass}. Residuals in the calibrated parameter relations therefore affect how closely the assigned mass reproduces the mass inferred from the fitted profiles.

As shown in Section~\ref{sec:halo_profile}, the concentration model exhibits a systematic trend in its residuals at high $\nu$. These halos are often rapidly growing systems with substantial variation in their internal structure, making their concentrations more difficult to describe with a simple relation. At low redshift, additional scatter remains in the
concentration residuals, suggesting that the model may not capture all relevant dependencies.

For $\alpha$, the adopted relation is motivated by the profile fits and the connection between halo structure and formation history. Although it captures part of the cosmology and redshift dependence, residuals at the $\sim10\%$ level remain. Incorporating the dependence on the primordial power
spectrum~\cite{Ludlow2017EIN,Brown2020EIN} or revisiting the choice of window function in the peak-height calculation~\cite{Brown2022EIN} may improve this description.

The $c$--$\alpha$ degeneracy also limits the calibration. As discussed in~\ref{app:degeneracy}, resolving the inner halo profiles is important for breaking this degeneracy. Higher-resolution simulations would extend the resolved profiles to smaller radii and help constrain the two parameters more independently.

The depletion-radius prescription could also be refined. We estimate the radius of each halo using the scaling relation based on $\Rvir$ in Equation~\ref{eq:scaling_relation}. Although $\Rid/\Rvir$ is largely insensitive to halo mass,
it depends on the mass accretion rate~\cite{Gao2023depletionradius,Zhou2026accretion}.
The adopted scaling relation does not capture the resulting halo-to-halo variation in $\Rid/\Rvir$. Incorporating this dependence into the boundary assignment would allow a more detailed assessment of the $\Rid$ catalog and support applications to individual halos.

Improved profile and boundary prescriptions would help
distinguish methodological scatter from genuine departures from universality. They would also help characterize the residual cosmology and redshift dependence and improve the ingredient models.

\section{Summary}
\label{sec:summary}
In this work, we investigate the statistical properties of halos defined by the $\Rid$ boundary across cosmologies and redshifts, with the aim of providing consistent ingredients for HEDRA (the Halo modEl based on the Depletion RAdius).
Accounting jointly for halo exclusion and mass reassignment, we calibrate the Einasto parameter relations used to determine the matching profiles and masses, and establish approximately universal descriptions of the halo mass function, halo bias, and reduced halo--halo correlation function. Our main conclusions are summarized as follows.

\begin{itemize}
    \item A consistent treatment of the new halo boundary requires both a revision of the host--subhalo hierarchy and a corresponding mass assignment. The exclusion criterion removes overlapping halos from the host catalog, while the matching profiles obtained through the deconvolution procedure of Y. Zhou and J. Han~\cite{Zhou&Han25} specify the matter distribution statistically associated with each halo population. The integrated matching profile provides the mass variable used to characterize the halo demographics.

    \item We calibrate the Einasto parameters $c$ and $\alpha$ using simulations in $w_0w_a{\rm CDM}+\Sigma m_{\nu}$ cosmologies. Building on the concentration model of B. Diemer and M. Joyce~\cite{Diemer19concentration} and the shape-parameter relation of L. Gao et al.~\cite{Gao08}, we incorporate additional dependence on dynamical dark energy for $c$ and on the effective growth rate $\alpha_{\rm eff}$ for $\alpha$. The resulting relations describe both parameters at approximately the $10\%$ level across the cosmologies and redshifts analyzed here, enabling the construction of the corresponding matching profiles and masses.

    \item Across the tested cosmologies and redshifts, the halo mass function and halo bias are nearly universal, with RMS fractional scatter of $\sim7\%$ and $\sim3\%$, respectively. The reduced halo--halo correlation function also exhibits approximate universality in the quasi-linear regime, with deviations at the $\sim10\%$ level. The fitting functions agree well with the measurements at similar accuracy levels, although relatively large scatter remains at the high-$\nu$ end of the HMF and the low-$\nu$ end of the bias relation. The bias relation is fitted independently, since the PBS prediction derived from the fitted HMF deviates from the measurements at low $\nu$. For halo--halo clustering, joining the universal power law to the perturbation-theory correlation function provides an approximate description at the $\sim10\%$ level. These prescriptions supply the demographic ingredients for HEDRA.

    \item Residual departures from universality remain. The HMF exhibits deviations of $20$--$40\%$ at high peak height, where larger statistical uncertainties also contribute to the observed scatter. For halo bias, the $z=0$ median relation is slightly offset from those at other redshifts, and the low-$\nu$ measurements exhibit increased scatter. The reduced halo--halo correlation function shows more pronounced departures from the power law for low-mass halo pairs, together with residual cosmology and redshift dependence.
\end{itemize}

Further improvements can be made to both the profile and boundary prescriptions. The calibrated $c$ and $\alpha$ relations retain residuals, and higher-resolution data would help reduce their degeneracy and improve the profile models. The adopted $\Rid$--$\Rvir$ scaling also does not capture the halo-to-halo variation associated with mass accretion
rate. Improving these prescriptions would help distinguish methodological scatter from genuine departures from universality and refine the ingredient models.

In Paper~II \cite{HEDRAII}, we use the fitting relations developed here as inputs to \textsc{Hedra} and obtain accurate clustering predictions across cosmologies and redshifts. The performance tests show comparable accuracy within and beyond the cosmological parameter range covered by \textsc{KUN}, supporting the application of these ingredient models over the tested range.

\Acknowledgements{This work is supported by the National Key R\&D Program of China (2023YFA1607800, 2023YFA1607801),  NSFC (12595312), China Manned Space Program (CMS-CSST-2025-A04), 111 project (No.\ B20019) and the Office of Science and Technology, Shanghai Municipal Government (grant Nos. 24DX1400100, ZJ2023-ZD-001). The Jiutian simulations were supported by China Manned Space Project (No.\ CMS-CSST-2021-A03). %We acknowledge the sponsorship from the Yangyang Development Fund. 
The computations for this work were performed on the \textsc{Gravity} supercomputer at the Department of Astronomy, Shanghai Jiao Tong University. The authors acknowledge the use of ChatGPT (OpenAI), Claude (Anthropic), and Kimi (Moonshot AI) for literature searches, drafting assistance, language editing, and programming assistance during the preparation of this manuscript. All scientific content, analyses, and conclusions are the authors' own, and the authors take full responsibility for the manuscript.}

\InterestConflict{The authors declare that they have no conflict of interest.}

\begin{appendix}
\section{Degeneracy of the concentration and the shape parameter}
\label{app:degeneracy}
\begin{figure*}[htbp]
    \includegraphics[width=\textwidth]{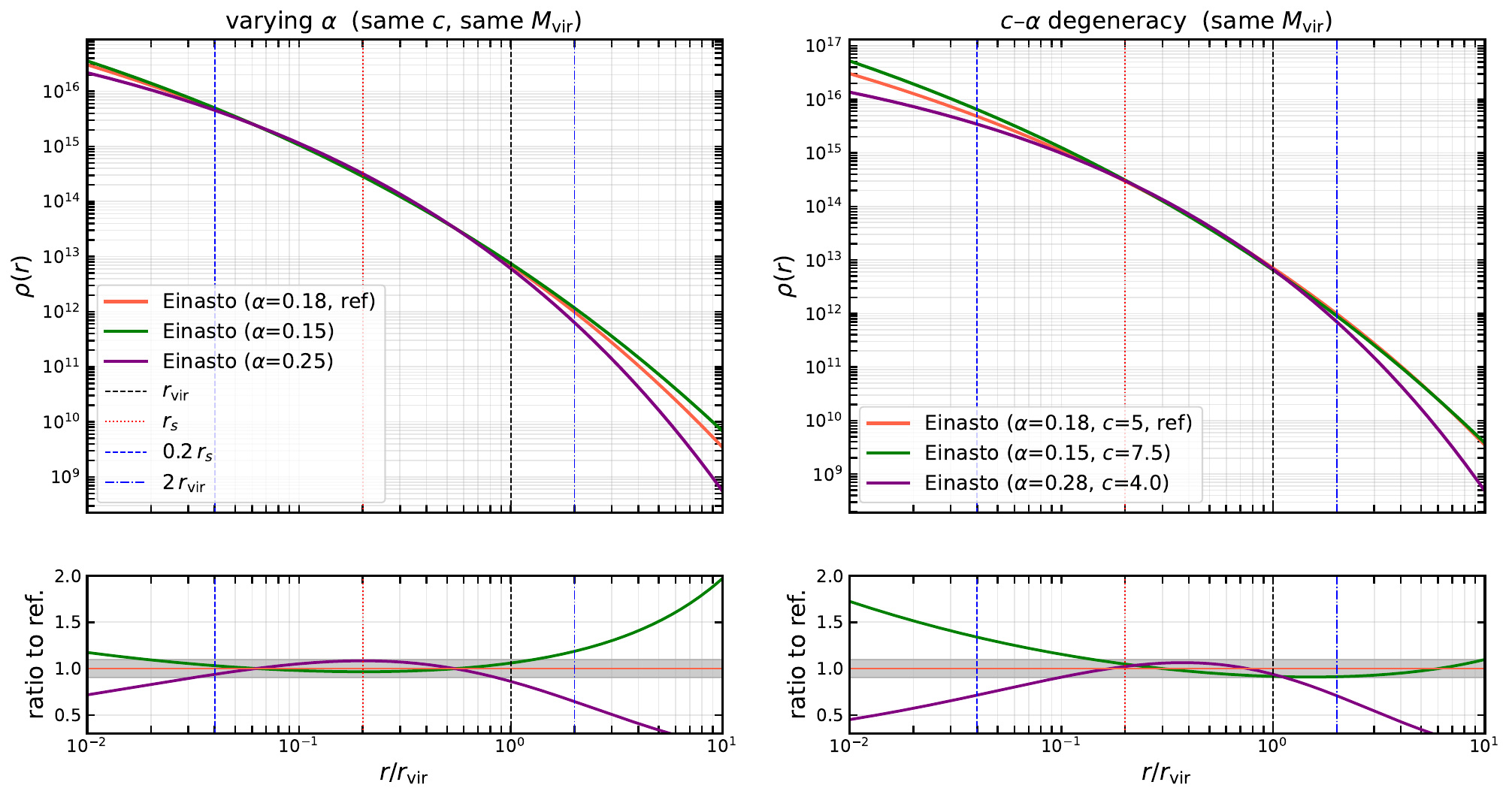}
    \caption{{Illustrative Einasto density profiles $\rho(r)$ for $M_{\rm vir}=10^{14}h^{-1}M_\odot$ at $z=0$ in c0000. Vertical lines mark characteristic radii: $r_s$ (red dotted), $\Rvir$ (black dashed), and the fitting-window boundaries $0.2r_s$ and $2\Rvir$ (blue dashed and dash-dotted, respectively). \textbf{Left column}: effect of varying the shape parameter $\alpha$ at fixed concentration $c=5$. Three profiles with $\alpha=0.15$, $0.18$ (reference), and $0.25$ are compared; the lower panel shows their ratios to the $\alpha=0.18$ reference, and the gray shaded band indicates $\pm10\%$. \textbf{Right column}: illustration of the $c$--$\alpha$ degeneracy at fixed virial mass.}}
    \label{fig:fitting_range}
\end{figure*}

Figure~\ref{fig:fitting_range} illustrates how the fitting range affects the constraints on the Einasto parameters. At fixed $c=5$, profiles with different $\alpha$ values agree
to within $\sim10\%$ over $r_s\lesssim r\lesssim\Rvir$,
but their differences grow rapidly beyond $\Rvir$: varying $\alpha$ from the reference value of $0.18$ to $0.15$ or $0.25$ induces deviations of $30$--$50\%$ near $2\Rvir$. Extending the fit beyond $\Rvir$ is therefore essential for constraining the profile curvature. The right panel illustrates the complementary $c$--$\alpha$ degeneracy at fixed virial mass. A larger concentration can be partially compensated by a smaller $\alpha$, and vice versa, so profiles with different parameter pairs can remain similar over $r_s\lesssim r\lesssim\Rvir$. Resolved measurements at $r<r_s$ are therefore required to break this degeneracy, motivating the resolution cut introduced in Section~\ref{sec:density_profile}.

\section{Halo mass functions for SO mass definitions}
\label{app:SO_universality}
\begin{figure*}
	\includegraphics[width=\textwidth]{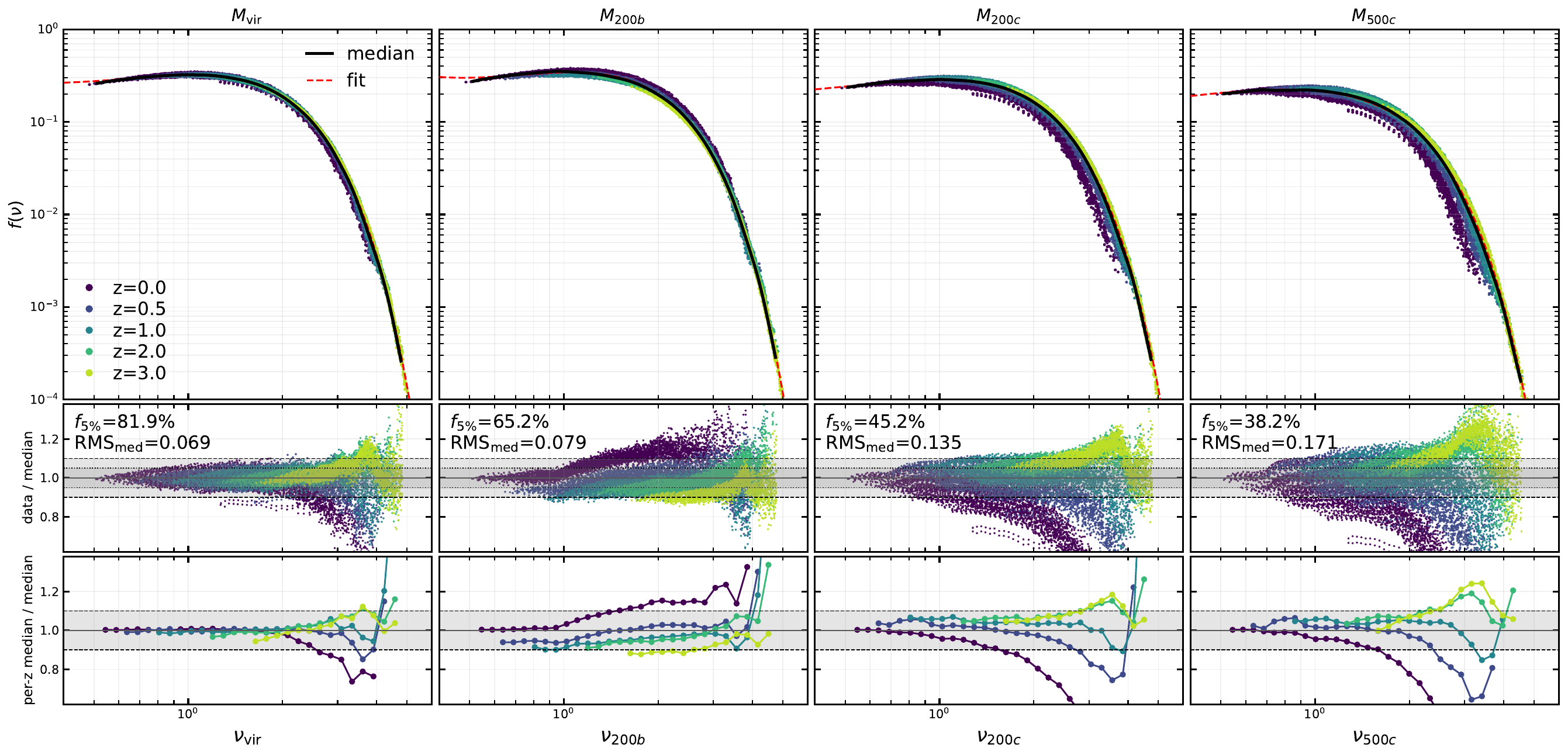}
    \caption{{Similar to Figure~\ref{fig:universal_masscatalog}, but for the multiplicity function $f(\nu)$ corresponding to four spherical-overdensity mass definitions, $\Mvir$, $M_{200{\rm b}}$, $M_{200{\rm c}}$, and $M_{500{\rm c}}$ in the \textsc{Rockstar} catalog.}}
    \label{fig:universal_HMF_SOmasses}
\end{figure*}

We measure the HMF for four spherical-overdensity mass
definitions in the \textsc{Rockstar} catalog:
$\Mvir$, $M_{200{\rm b}}$, $M_{200{\rm c}}$, and
$M_{500{\rm c}}$, as shown in Figure~\ref{fig:universal_HMF_SOmasses}. The SO mass definitions exhibit different types of departures from universality. In particular, the $M_{200{\rm c}}$ and $M_{500{\rm c}}$ cases show substantial scatter among cosmologies at fixed redshift, especially at low redshift, together with pronounced offsets between the per-redshift medians and the full-data median. The $M_{200{\rm b}}$ definition reduces the cosmology-dependent scatter to some extent, but its residual redshift dependence remains significant. The $\Mvir$ definition performs better overall than the other SO definitions considered here, but still exhibits significant redshift dependence for $\nu>2$.

\section{Halo bias for SO mass definitions}
\label{app:HB_SOmasses}
\begin{figure*}
	\includegraphics[width=\textwidth]{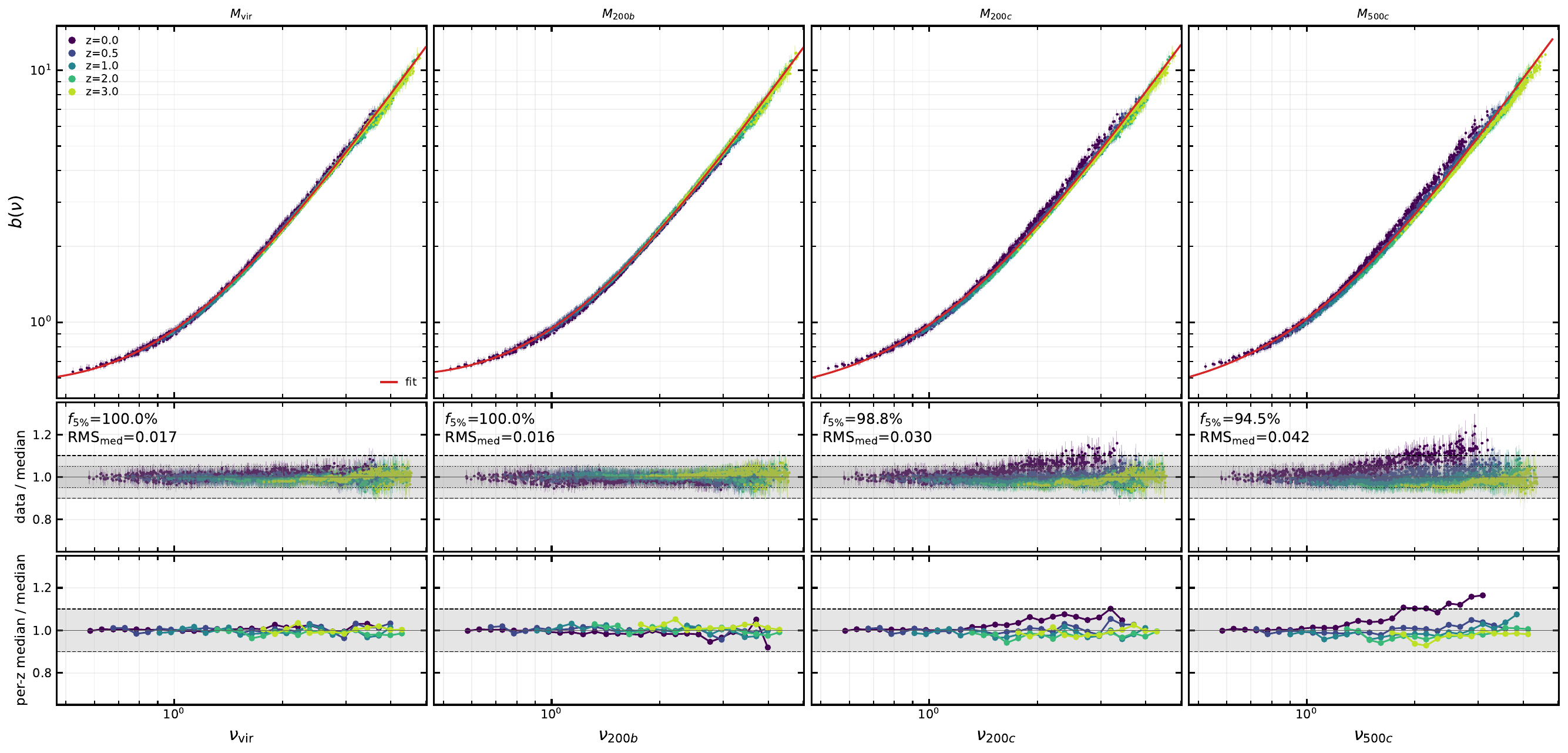}
    \caption{{Similar to Figure~\ref{fig:universal_bias}, but for the halo bias corresponding to the four SO mass definitions $\Mvir$, $M_{200{\rm b}}$, $M_{200{\rm c}}$, and $M_{500{\rm c}}$ in the \textsc{Rockstar} catalog.}}
    \label{fig:universal_bias_SOmasses}
\end{figure*}

In Figure~\ref{fig:universal_bias_SOmasses}, we show the $b$--$\nu$ relations for four SO mass definitions in the \textsc{Rockstar} catalog: $\Mvir$, $M_{200{\rm b}}$, $M_{200{\rm c}}$, and $M_{500{\rm c}}$. All four cases exhibit approximate universality, with $f_{5\%}>90\%$. The $M_{200{\rm c}}$ and $M_{500{\rm c}}$ definitions show noticeable redshift dependence, particularly at $z=0$. The $\Mvir$ and $M_{200{\rm b}}$ cases exhibit tighter universality than the $\Mein$ case shown in Figure~\ref{fig:universal_bias}.

\end{appendix}

\bibliographystyle{scpma}
\bibliography{sample701}{}

\end{multicols}
\end{document}